# Thermomechanical Assessment of Power Devices Using Lucas-Kanade Tracking and AI-Based Denoising of Motion-Magnified Optical Measurements

**Moreno d’Ambrosio*, Amir Ghorbani Ghezeljehmeidan**, Chiara Tripodi*, Angelo A. Messina***, Salvatore Patanè*, and Justin Dauwels****

** Department of Mathematics and Computer Sciences, Physical Sciences and Earth Sciences (MIFT), University of Messina, Messina, Italy (moreno.dambrosio@studenti.unime.it, chiara.tripodi@studenti.unime.it, salvatore.patane@unime.it)*

**Department of Microelectronics, TU Delft, Delft, The Netherlands (amir.ghorbani@tudelft.nl, j.h.g.Dauwels@tudelft.nl)

*** R&D and Innovation Portfolio Manager, STMicroelectronics, Catania, Italy (angelo.messina@st.com)

**Abstract**: In power electronics, thermomechanical phenomena are among the main mechanisms underlying device failure, particularly, where high currents and voltages generate significant heat. Nevertheless, many fabrication protocols still lack adequate assessment of these phenomena in finished devices, potentially underestimating the impact of resulting mechanical stresses and strains on device reliability and lifetime. Since typical deformations range from hundreds of nanometers to a few micrometers, their reliable measurement remains challenging. Laser interferometry provides high sensitivity to nanometer-scale displacements, but its point-wise nature requires sequential scanning of the surface, resulting in a time-consuming process. Motion magnification offers a faster and more cost-effective alternative by amplifying selected frequency components in optical recordings. In this work, dense point tracking is applied to motion-magnified videos to estimate surface displacement fields. A U-Net is then trained to suppress the noise amplified by the motion-magnification process while preserving the displacement patterns, enabling quantitative surface-displacement measurements using optical recordings.

## 1. INTRODUCTION

Reliability of power semiconductor devices remains an active research topic as these components are increasingly deployed in applications requiring high efficiency, power density, and switching speed. The growing adoption of wide-bandgap semiconductors, particularly silicon carbide and gallium nitride, has further increased interest in device reliability (Buffolo et al., 2024). Since SiC power MOSFETs retain a device architecture broadly related to that of conventional silicon MOSFETs, established reliability tests can often be adapted to them, with due consideration of SiC-specific degradation mechanisms (Abdelaleem et al., 2026). GaN power HEMTs, by contrast, rely on a different device structure and exhibit technology-specific phenomena that require dedicated reliability assessment, while offering fast-switching capabilities suited to high-frequency power conversion (Haziq et al., 2022). In conventional AlGaN/GaN HEMTs, a two-dimensional electron gas (2DEG) forms at the AlGaN/GaN heterointerface as a result of spontaneous and piezoelectric polarization effects. Since the piezoelectric contribution depends on mechanical strain, characterizing the thermomechanical response of GaN HEMTs is relevant to understanding their behavior under electrical and thermal loading and its potential implications for device integrity and reliability (d’Ambrosio et al., 2026).

Several approaches can be used to investigate the mechanical response of power devices at the die level. Laser Doppler Vibrometry (LDV) provides highly sensitive measurements of surface displacement, including fast transients (Anoldo et al., 2021). However, point-by-point scanning can require long acquisition time to characterize the entire device surface. Raman spectroscopy provides spatially resolved information on stress and strain through shifts in the material’s vibrational spectrum (Beechem et al., 2009), although depth profile mapping can be time-consuming. Finite-element models, in turn, can predict internal stress and strain distributions, but their accuracy depends on suitable material properties and boundary conditions, as well as validation against experimental measurements (Jones et al., 2015).

An alternative approach consists of infer surface motion from images acquired by optical cameras, enabling measurements across a field of view without scanning each point individually. In full-field speckle interferometry, coherent laser light scattered by the device produces an interference pattern whose phase changes with surface deformation, allowing the displacement field to be reconstructed. However, speckle decorrelation and discontinuities in the displacement field can complicate phase unwrapping, particularly in heterogeneous structures such as power devices (Borza & Gautrelet, 2015). Digital image correlation estimates displacement by correlating surface patterns across successive images. However, while a single camera can measure in-plane displacement, recovering out-of-plane (OOP) motion requires a stereo configuration with two calibrated cameras (Schiffmacher et al., 2021), increasing the complexity of the optical setup. This can be a disadvantage when a simpler, single-camera solution is preferred. Motion magnification (MM) enhances subtle movements in video sequences by amplifying image motion within selected temporal frequency bands, rather than directly estimating displacement from phase variations or pattern correlations. This approach has been adopted for structural vibration analysis and biomedical imaging (Chen et al., 2015; Hong et al., 2018).

In this work, MM is investigated as a potentially cost-effective and time-efficient alternative to scanning laser vibrometry for measuring surface displacements in a GaN HEMT using a single high-speed optical camera. Unlike scanning laser vibrometry, which requires sequential measurements at different locations, the optical approach captures all locations within the camera's field of view simultaneously, enabling faster acquisition of spatially distributed displacement data. Displacement traces are extracted from motion-magnified videos through point tracking and compared with reference measurements obtained using a scanning laser vibrometer. To mitigate noise and processing artifacts in the optical traces, a lightweight neural network is trained using paired optical and interferometric measurements from a subset of surface points and evaluated on points excluded from training. This proof-of-concept study assesses whether combining MM, point tracking, and data-driven refinement can provide quantitative displacement estimates using a relatively simple optical setup.

## 2. EXPERIMENTAL SETUP AND METHODOLOGY

### *2.1 Experimental setup*

The device under test (DUT) is a commercial enhancement-mode (e-mode) GaN high-electron-mobility transistor (HEMT), manufactured and decapsulated by STMicroelectronics. The DUT is operated in a pulsed circuit configuration in which a power supply provides the drain-source voltage ($V_{ds}$) and maintains a 120 mF capacitor bank in a charged state. The gate-drive signal is generated using a National Instruments PCIe-6353 board, switching the transistor on for 10 ms per pulse. At the end of each pulse, the gate voltage returns to its off-state level, causing the drain current to fall rapidly. This rapid current transition can produce voltage overshoots due to parasitic inductance in the connecting cables. To mitigate these overshoots, a small capacitor is connected between the drain and source terminals in close proximity to the DUT. The probing pulses are designed to avoid overstressing the device while producing measurable surface displacements (Fig. 1).

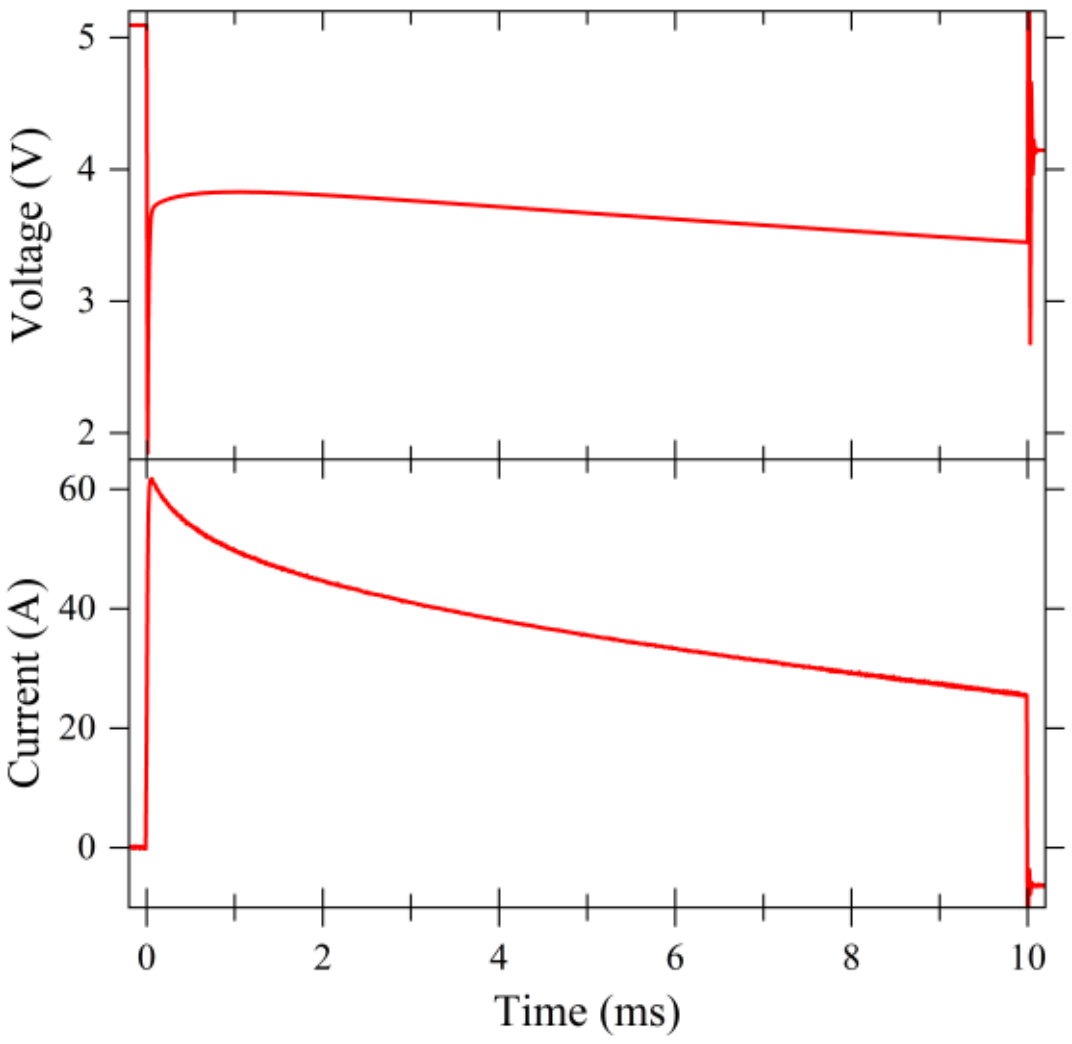

Figure 1. Employed drain-source voltages and current for probing.

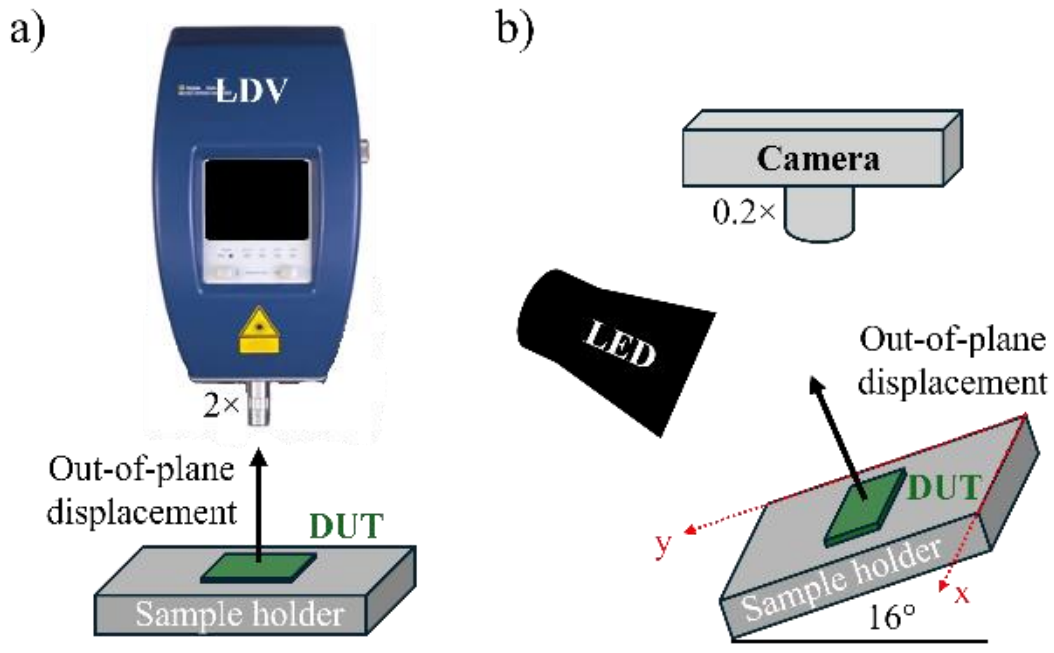

Figure 2. **(a)** Schematic of the laser Doppler vibrometer setup. **(b)** Schematic of the optical setup.

Two experimental setups are used to measure the displacement of the DUT surface (see Fig. 2). The first employs a Polytec MSA-500 scanning laser vibrometer equipped with a 2× magnification lens, which serves as the reference measurement instrument. It provides displacement sensitivity in the order of tens of nanometers and temporal resolution in the order of hundreds of nanoseconds. The device surface is scanned point by point according to the measurement grid shown in Fig. 3. At each of the 343 measurement points, ten displacement traces are acquired at a sampling rate of 25.6 kHz, synchronized with the probing pulses, and averaged to obtain the reference displacement signal.

The second setup, developed in (Tripodi, 2026), uses an OPTRONIS CR450X3 high-speed camera, with a native resolution of 800 × 600 pixels and a maximum frame rate of 10000 frames per second (fps). Since the dominant displacement is expected to occur along the z-axis, perpendicular to the DUT surface, the sample holder is tilted by 16° relative to the camera's viewing axis. This configuration allows out-of-plane motion to produce a measurable displacement in the image plane, while maintaining a sufficiently large projected area of the DUT. Because the displacement transient is expected to have a steep rising edge, the camera is operated at its maximum frame rate to maximize temporal resolution. However, acquisition at 10000 fps imposes two main constraints: the available image window is reduced to 160 × 100 pixels, and the exposure time is limited to 100 µs. To accommodate the DUT within the reduced image window, an optical system providing a magnification of 0.2× is used. In addition, a dedicated illumination system based on a continuously illuminated white LED is employed to ensure sufficient image brightness despite the short exposure time.

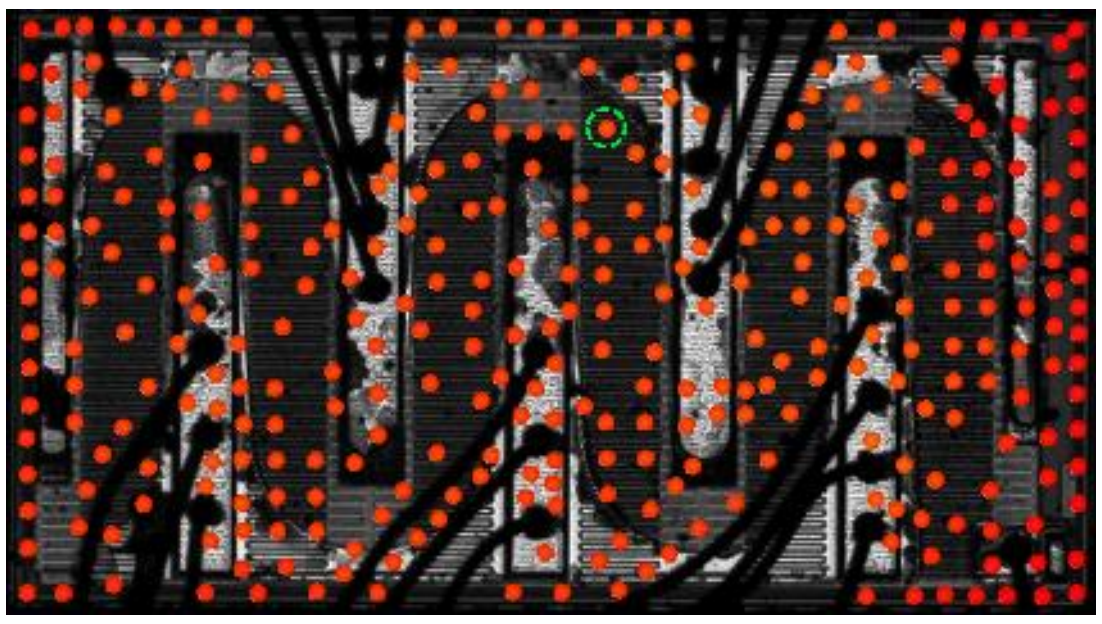

Figure 3. Optical image of the DUT with the LDV measurement grid overlaid.

### *2.2 Motion magnification*

Motion magnification is based on the decomposition of video frames into spatial-frequency bands and orientations, allowing subtle image variations associated with motion to be selectively enhanced. In the phase-based approach adopted in this work, each frame is decomposed using a multiscale, orientation-selective representation, such as a complex steerable pyramid (Freeman & Adelson, 1991; Simoncelli et al., 1992). The resulting complex coefficients are expressed in terms of amplitude and phase, whose temporal variations encode local image motion. The phase variations are then temporally filtered and amplified by a suitable factor, while the amplitude components are retained. Finally, the modified coefficients are recombined to reconstruct the video sequence, in which the apparent motion of the observed structures is enhanced (Wadhwa et al., 2013).

In conventional applications, temporal band-pass filters are often employed in MM to isolate motion within a selected frequency range, particularly when the phenomenon of interest involves periodic oscillations. In the present application, however, the displacement is associated with a single transient event rather than sustained periodic motion. A frequency analysis of the reference LDV signals showed that 99.46% of the total spectral power is concentrated below 50 Hz. A modified version of the MATLAB code publicly released in (Wadhwa et al., 2013) was adopted, using a temporal low-pass filter with a cutoff frequency of 50 Hz to retain the dominant frequency components of the displacement evolution. The original video sequences may also contain noise and fluctuations that can be amplified alongside the motion of interest. Therefore, the amplification factor must be selected to balance motion enhancement against noise amplification and processing artifacts. This trade-off is particularly relevant when using a low-pass filter, which retains a range of temporal frequency components rather than isolating a narrow frequency band. Accordingly, an amplification factor of 20 was selected.

### *2.3 Neural network*

The displacement traces obtained through point tracking are refined using a one-dimensional U-Net (Ronneberger et al., 2015), as shown in Fig. 4. The network performs convolutions along the temporal dimension, processing one measurement point at a time. The input channels comprise the displacement magnitude and its horizontal and vertical components, each consisting of 1112 samples separated by 0.1 ms

To achieve multiscale feature extraction, a five-stage encoder was adopted, with 24, 48, 96, 192, and 192 channels, respectively. This configuration progressively increases the feature representation capacity while limiting model complexity by keeping the channel count constant in the deepest stages, providing a trade-off between feature extraction capability and computational cost. Each stage contains two convolutional layers with a kernel size of five, each followed by batch normalization and a rectified linear activation. Channel dropout with a probability of 0.15 is applied between the two layers, and max-pooling reduces the temporal resolution by a factor of two. The bottleneck contains 192 channels and 35 samples. The decoder restores the temporal resolution through transposed convolutions and concatenates the corresponding encoder features through skip connections. A final convolution with a kernel size of one and a softplus activation produces a non-negative displacement amplitude, which is cropped to the original record length. The network contains approximately 2.6 million trainable parameters.

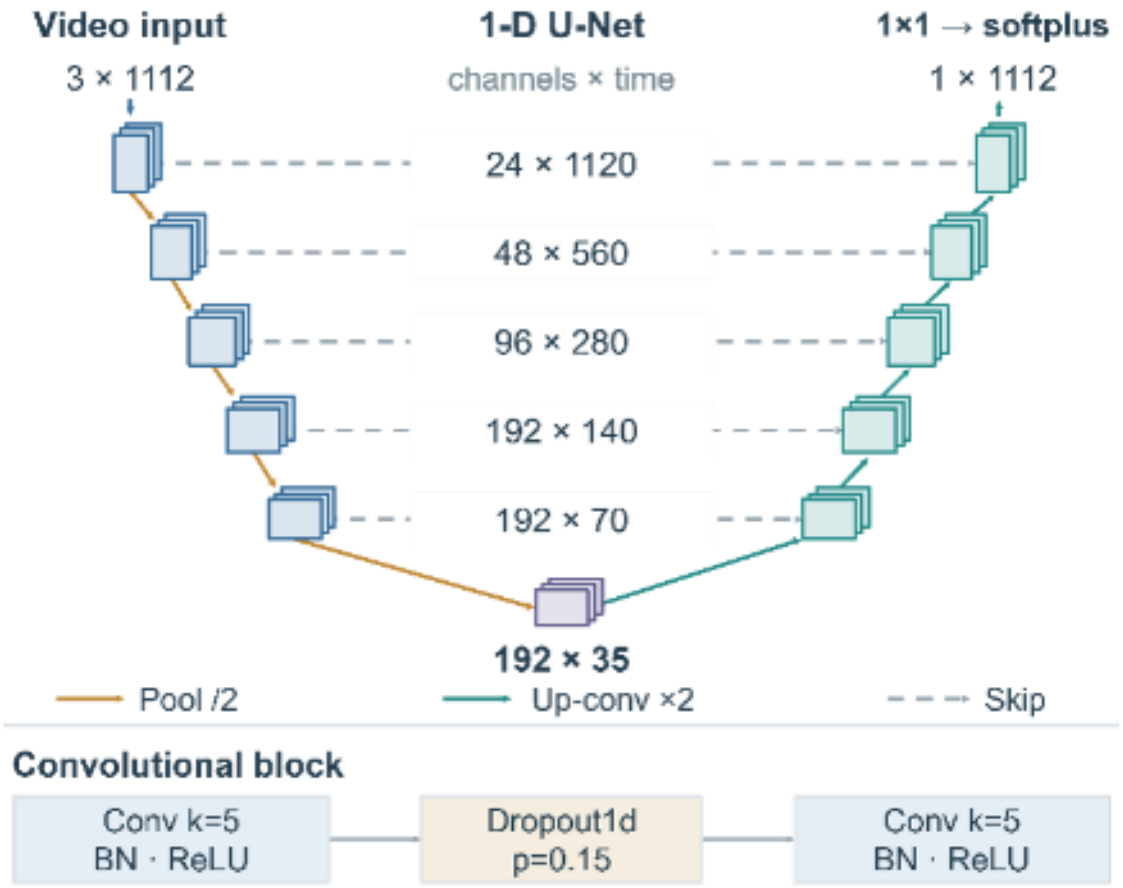

Figure 4. Schematic of the one-dimensional U-Net architecture.

### *2.4 Data preparation and training*

The normalized coordinates of the 343 measurement points are defined on the optical image of the DUT (Fig. 3) and tracked in the magnified video using pyramidal Lucas-Kanade (LK) tracking with a $5 \times 5$-pixel window and two pyramid levels (Lucas & Kanade, 1981). The reference frame is refreshed every ten frames. Tracks containing a displacement jump greater than 0.5 pixels between consecutive frames are discarded. This criterion excludes 33 points, leaving 310 points for the NN analysis.

The usable points are randomly divided into training, validation, and test sets using a fixed seed of 42. Thirty percent are reserved for testing, and 15% of the remaining points are used for model validation, giving 184 training, 33 validation, and 93 test points. The split is performed at the measurement-point level, with all points extracted from the same high-speed video acquisition. Therefore, the validation assesses the model's ability to refine measurements at locations excluded from training under the same acquisition conditions. It does not constitute an independent-acquisition test or establish generalization across different devices or operating conditions. The three motion channels are divided by the pooled standard deviation of the horizontal and vertical training displacements.

Training uses the Adam optimizer (Kingma & Ba, 2015) with an initial learning rate of $2 \times 10^{-4}$, a weight decay of $3 \times 10^{-4}$, and a cosine learning-rate schedule over a maximum of 2500 epochs. Each epoch contains a single batch of all 184 training points. Gaussian noise with a standard deviation of 0.05 is added to all normalized input channels during training. The loss combines normalized Mean Squared Error ($MSE_{norm}$), a temporal smoothness penalty, $(1 - SSIM)$, and $(1 - r_{peak})$, with respective weights of 1, 0.05, 0.3, and 0.5.

$$L_{amp} = MSE_{norm} + 0.05 \cdot Smoothness$$

$$L_{shape} = 0.30 \cdot (1 - SSIM)$$

$$L_{spatial} = 0.50 \cdot (1 - r_{peak}) \tag{1}$$

Here, MSE is divided by the training MSE of the mean LDV curve, SSIM is the structural similarity over a 65-sample window, and $r_{peak}$ is the correlation of peak amplitudes across points. The smoothness term penalizes squared differences between consecutive samples, while the peak-correlation term encourages the network to retain point-to-point amplitude differences.

## 3. RESULTS AND DISCUSSION

### *3.1 Unrefined tracking results*

Fig. 5 compares frames extracted from the original (top row) and motion-magnified (bottom row) videos. For each video, the left and center columns show the frames acquired before the electrical pulse and at the end of the pulse, respectively. The right column shows the corresponding difference image: grey indicates no change in pixel intensity, while white and black indicate positive and negative variations, respectively. The motion magnification makes the surface movements more apparent, allowing them to be quantified through LK point tracking. The displacements along the horizontal (x) and vertical (y) image axes are initially expressed in pixels. Taking into account the optical magnification (0.2×), the amplification factor introduced by the motion-magnification algorithm (20×), and the camera pixel pitch (14 µm), the corresponding physical displacement, ΔL, along either image-plane direction is calculated as:

$$\Delta L[\mu m] = \frac{\Delta L[px] \cdot 14\ \mu\mathrm{m}}{0.2 \cdot 20} \ . \tag{2}$$

Because of the 16° inclination of the sample holder, most of the out-of-plane displacement contributes to the motion detected along the vertical image axis. Assuming that in-plane displacement is negligible, the OOP component can be estimated from the measured displacement along the vertical image direction (y-axis) as:

$$d = \frac{\Delta L_y}{\sin 16} \ . \tag{3}$$

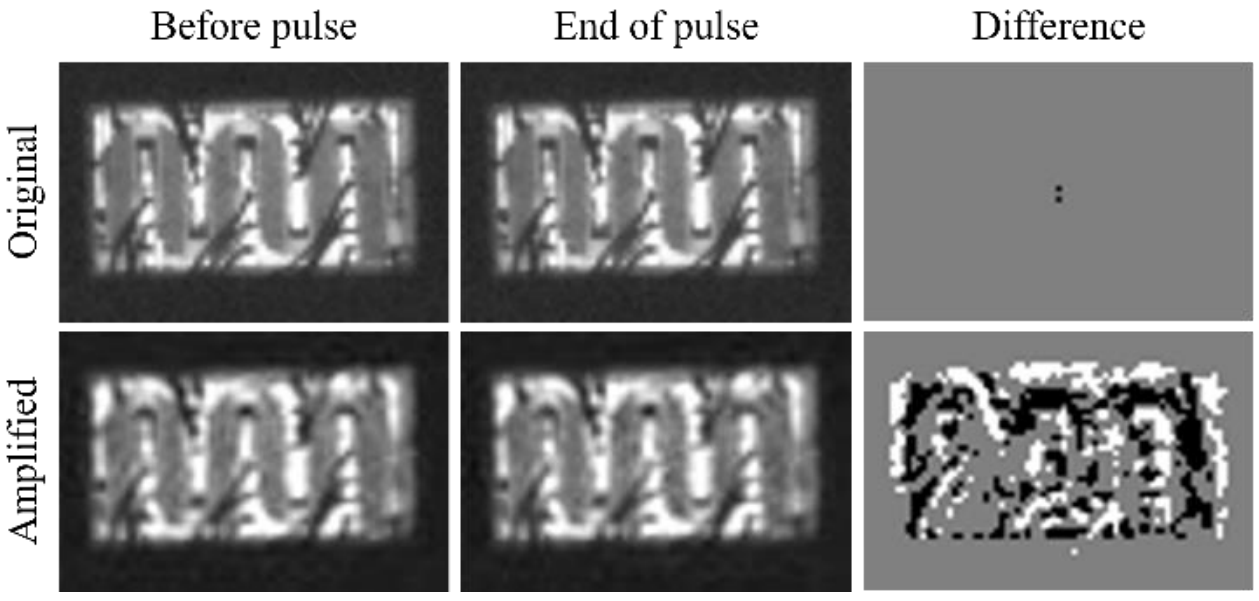

Figure 5. Frames extracted from the original (top row) and motion-magnified (bottom row) DUT videos. Each row shows the frame acquired before the electrical pulse (left), the frame acquired at the end of the pulse (center), and the corresponding pixel-intensity difference image (right).

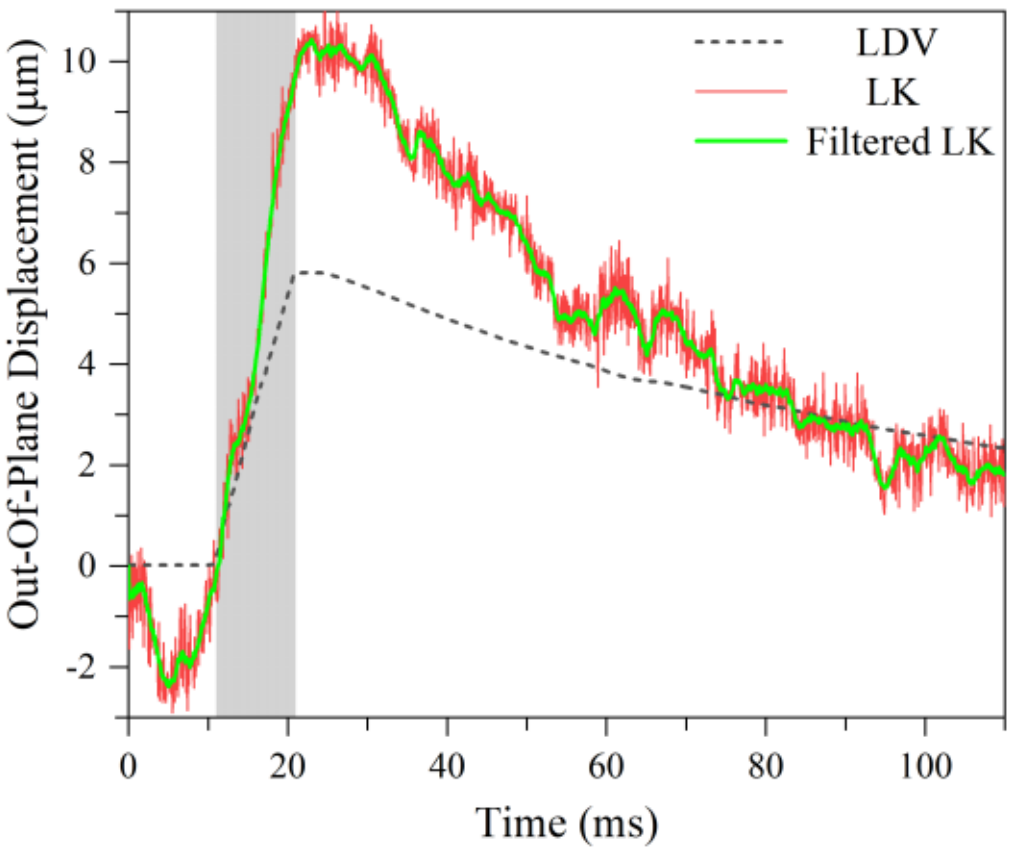

Figure 6. Out-of-plane displacement at point P184, highlighted in Fig. 3, measured using the scanning laser vibrometer (black dashed curve) and estimated through raw LK tracking (red solid curve) and moving-average-filtered LK tracking (green solid curve). The gray-shaded area indicates the duration of the electrical pulse.

Fig. 6 compares the LDV reference displacement (black dashed curve) with the displacement estimated through LK tracking (red solid curve) at point P184, highlighted in Fig. 3. As shown, the displacement trace obtained through point tracking exhibits considerable noise. As a simple denoising baseline, the raw LK displacement trace was additionally processed using a moving-average filter with a window of 10 samples (1 ms at the camera frame rate of 10,000 fps). The resulting trace is shown as a green solid curve. This filter was selected to attenuate high-frequency fluctuations without substantially altering the shape of the rising edge. Despite this filtering, the estimated OOP displacement remains substantially different from the LDV reference, mainly due to artifacts introduced by the MM processing. These limitations motivate the use of a neural network-based approach to refine the optical measurements and improve their agreement with the reference measurements.

### *3.2 Neural network-based refinement*

Fig. 7 compares the interferometric measurements, the raw LK tracking results, and the NN-refined displacement traces at three representative test points: P184, previously shown in Fig. 6, the best-performing point (P65), and the worst-performing point (P342). Good agreement between the NN-refined traces and the interferometric measurements can be observed in the top and middle plots of Fig. 7. At the worst-performing point, however, some overestimation and spurious oscillations remain during the relaxation phase.

To further assess the performance of the proposed approach, Fig. 8 shows the distribution of the Root Mean Square Error (RMSE) across all test points P:

$$RMSE_P = \sqrt{\frac{1}{1112} \sum_{frame=1}^{1112} \left(d_{P,frame}^{NN} - d_{P,frame}^{LDV}\right)^2} \ . \tag{4}$$

Only two points exhibit an RMSE higher than 0.6 µm; both are located in the lower-right corner of the device, where illumination was particularly poor. For the remaining points, the RMSE ranges from 0.09 to 0.45 µm. To account for the different displacement amplitudes at each point, the RMSE was also normalized (NRMSE) by the corresponding peak-to-peak displacement measured by the LDV. Table 1 reports the mean RMSE and NRMSE values across all test points for the raw LK tracking, the LK tracking after moving-average filtering with a 10-sample window, and the NN-refined signals. The quantitative results reported in Table 1 confirm the qualitative comparison shown in Fig. 6. The NN-based refinement achieves substantially lower errors than both raw LK tracking and the conventional moving-average filter. Compared with raw LK tracking, the mean RMSE decreases from 2.10 μm to 0.21 μm, while the mean NRMSE drops from 39.7% to 4.0%. The improvement is similar with respect to the moving-average baseline, for which the corresponding values are 2.06 μm and 38.9%. These results indicate that simple temporal smoothing provides only a marginal improvement over raw tracking and is not sufficient to correct the larger deviations affecting LK displacement estimates from motion-magnified videos. In contrast, the NN-based approach provides considerably closer agreement with the LDV reference measurements.

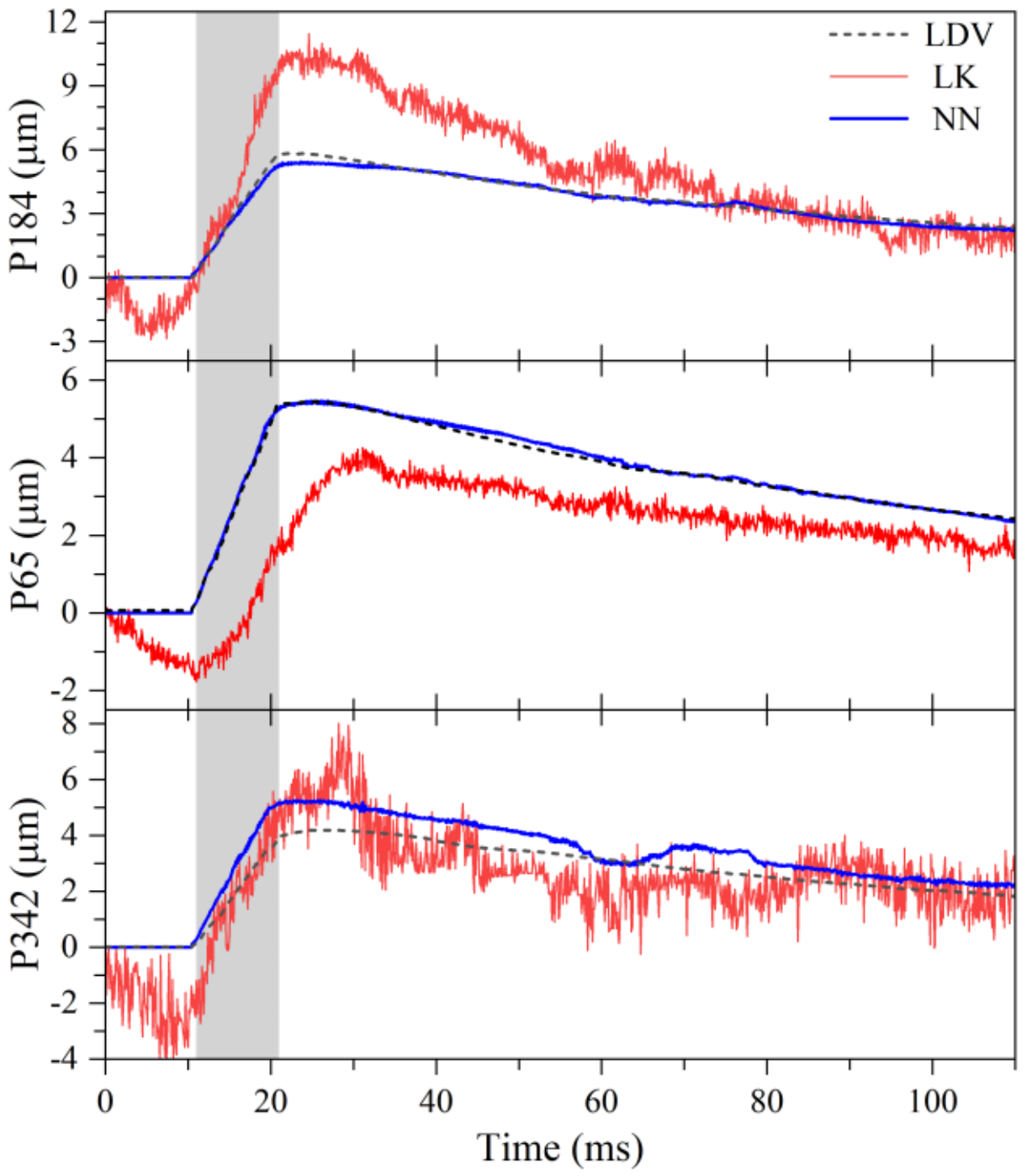

Figure 7. Out-of-plane displacement at P184 (top), the best-performing test point P65 (middle), and the worst-performing test point P342 (bottom). The displacement is measured using the scanning laser vibrometer (black dashed curve), estimated through raw LK tracking (red solid curve), and obtained after neural network refinement (blue solid curve). The gray-shaded area indicates the duration of the electrical pulse.

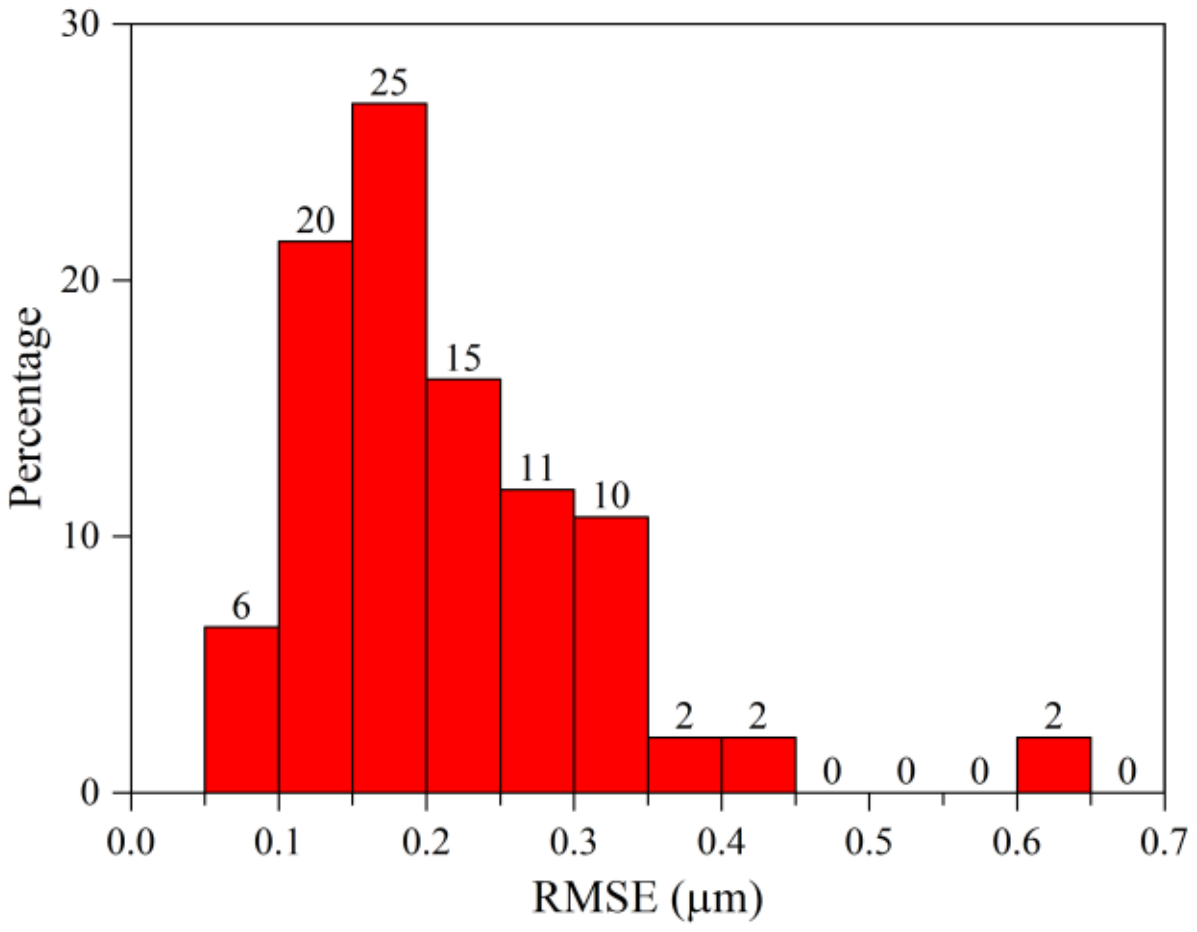

Figure 8. Distribution of RMSE between the LDV measurements and the NN-refined displacement traces across the 93 test points. Each bin is labelled with the number of points it contains.

Table 1. Mean RMSE and NRMSE across the 93 test points for raw LK tracking, moving-average-filtered LK tracking, and NN-refined displacement signals.

| | LK | Filtered-LK | NN |
| --- | --- | --- | --- |
| RMSE (μm) | 2.10 | 2.06 | 0.21 |
| NRMSE (%) | 39.7 | 38.9 | 4.0 |

## 4. CONCLUSION AND FUTURE PERSPECTIVES

This work investigated the use of motion magnification and point tracking to estimate surface displacements in a GaN HEMT using a single high-speed optical camera. The comparison with scanning laser vibrometer measurements highlighted the potential of the proposed optical approach, while also revealing limitations associated with noise and processing artifacts introduced by motion magnification. To mitigate these effects, a U-Net-based neural network was trained using paired optical and interferometric measurements.

The refined displacement traces showed substantially better agreement with the reference measurements than both raw LK tracking and conventional moving-average filtering. Across the test points, the NN-based approach achieved a mean RMSE of 0.21 μm and a mean NRMSE of 4.0%, compared with 2.06 μm and 38.9%, respectively, for raw filtered-LK tracking. These results demonstrate that the proposed network can compensate for errors that cannot be adequately addressed through simple temporal smoothing. The remaining discrepancies were mainly observed in regions affected by poor illumination, suggesting that image quality remains an important factor in the reliability of the proposed method.

Future work will focus on assessing the generalization capability of the network using independent video acquisitions. Training on a subset of videos and testing on previously unseen recordings would provide a more stringent evaluation of the approach and help determine its robustness under different acquisition conditions. This would represent a further step towards a reliable, non-contact method for surface displacement measurements and the thermomechanical characterization of power devices.

## ACKNOWLEDGEMENTS

This work is supported by the R-PODID project, which is funded by the Chips Joint Undertaking and its members, including the top-up funding by National Authorities of Italy, Turkey, Portugal, The Netherlands, Czech Republic, Latvia, Greece, and Romania under grant agreement No. 101112338. Funded by the European Union. Views and opinions expressed are however those of the author(s) only and do not necessarily reflect those of the European Union or the granting authority. Neither the European Union nor the granting authority can be held responsible for them.

## DECLARATION OF GENERATIVE AI AND AI-ASSISTED TECHNOLOGIES IN THE WRITING PROCESS

During the preparation of this work, authors used ChatGPT (OpenAI) to improve the language, and readability of the manuscript. Authors reviewed and edited the text as needed and take full responsibility for the content of the publication.